# Tianwen-2 target (469219) Kamo‘oalewa is most consistent with an enstatite achondrite

M. R. M. Izawa[a,b*], J. M. Sunshine[c], E. A. Cloutis[b], D. M. Applin[b]

[a]Institute for Planetary Materials, Okayama University, 827 Yamada, Misasa, Tottori 682-0193, Japan

[b]Department of Geography, University of Winnipeg, 515 Portage Avenue, Winnipeg, Manitoba R3B 2E9, Canada

[c]Department of Astronomy and Department of Geological, Environmental, and Planetary Sciences, University of Maryland, College Park, MD 20742, USA

[*]Corresponding author: matthew.izawa@gmail.com

## Abstract

(469219) Kamo‘oalewa, the Tianwen-2 sample-return target, has been interpreted from telescopic data as lunar ejecta, a space-weathered primitive ordinary chondrite, or an enstatite–oldhamite assemblage, as found in enstatite achondrites (aubrites), from melted bodies with iron-poor silicates. We compared 1894 reflectance spectra with Kamo‘oalewa's in brightness, in spectral shape, and in two bands: the 2 µm band, which Kamo‘oalewa lacks, and the band near 1 µm, reported as faint in its James Webb Space Telescope spectrum. Among rock surfaces, the nearest laboratory form for a body this small, and bright enough for the lower limit of its modeled albedo, 12 of 13 aubrite spectra have no 2 µm band and at most a weak band near 1 µm, against none of 23 lunar spectra and none of three ordinary chondrite spectra. Enstatite chondrites are too dark, and among powders, some lunar impact melts and fine soil come nearly as close as aubrites. An enstatite–oldhamite assemblage such as an aubrite is most consistent with Kamo‘oalewa, whether its reported band near 1 µm is real or an artifact. In a returned sample, it would be recognized by nearly FeO-free enstatite and by oldhamite, which is best kept from moisture until examined.

## Main

The asteroid (469219) Kamo‘oalewa is the most stable known quasi-satellite of the Earth, persisting in its quasi-satellite configuration for hundreds of years (de la Fuente Marcos and de la Fuente Marcos, 2016). Tianwen-2, a sample-return mission (e.g., Hu et al., 2023), reached Kamo‘oalewa in July 2026 and first sampled it on 5 December 2026 (China National Space Administration, 2026). Sharkey et al. (2026) obtained a near-infrared spectrum of Kamo‘oalewa with the James Webb Space Telescope (JWST) that is less red than the previous ground-based near-infrared measurements of Sharkey et al. (2021), and reported a faint absorption near 0.93 µm and no 2 µm band.

Three interpretations of the spectra of Kamo‘oalewa have been proposed: lunar ejecta, an ordinary chondrite, a stony meteorite from a body that never melted, darkened and reddened by exposure to space (space weathering; Pieters and Noble, 2016), and a reduced assemblage rich in enstatite ($MgSiO_3$) and carrying oldhamite (CaS). Iron in pyroxene, the mineral group of enstatite, absorbs light near 1 and 2 µm (Klima et al., 2007). Aubrites formed under highly reducing conditions, and consist mostly of nearly

FeO-free enstatite, with metal and troilite (Keil, 2010). Sharkey et al. (2021) found the red-sloped ground-based spectrum closest to space-weathered lunar-like silicates among the material analogs they compared, and took the comparison as support for an origin as lunar ejecta. In the dynamical models of Jiao et al. (2024), ejecta from the lunar crater Giordano Bruno can reach and occupy Earth co-orbital space, whereas Fenucci et al. (2026) found a main-belt origin statistically more likely. Zhang et al. (2026) re-analyzed the ground-based spectrum, found a band near 1 µm deeper than the one reported from JWST, and proposed that the surface of Kamo‘oalewa is probably ordinary-chondritic and at an advanced stage of space weathering, without ruling out a lunar composition. Sharkey et al. (2026) compared the faint band near 0.93 µm, the missing 2 µm band and the high albedo of Kamo‘oalewa with oldhamite-bearing compositions rich in enstatite, and judged it plausible that its surface is similar to that of E-type asteroids, bright asteroids long linked to aubrites. Ma et al. (2026) compared the ground-based visible spectrum with 3437 spectra of lunar samples and meteorites from the Reflectance Experiment Laboratory (RELAB) and, adding the near-infrared slope and albedo from JWST, named aubrites and synthetic anorthite, a calcium-rich plagioclase, as the leading candidates.

Before Hayabusa returned LL-chondrite particles from Itokawa (Nakamura et al., 2011), its spectrum had been read both as an LL chondrite (Binzel et al., 2001) and as a partially melted primitive achondrite (Abell et al., 2007); the spectrum of Kamo‘oalewa poses a similar choice, between a primitive and a differentiated parent body.

Here, before Tianwen-2 returns a sample of Kamo‘oalewa, we compare its spectrum with laboratory spectra of enstatite–oldhamite assemblages such as the aubrites, enstatite achondrites from bodies that melted and differentiated (Keil, 2010), unlike the primitive enstatite chondrites, beside those of lunar soils, rocks and meteorites and of ordinary chondrites. Unlike Ma et al. (2026), we compare the whole spectrum over 0.38–2.5 µm in shape, test, in every spectrum bright enough, the two bands that Sharkey et al. (2026) compared with oldhamite-bearing compositions, add spectra not held by RELAB, among them aubrite slabs reported here for the first time, and compare rock surfaces with rock surfaces. We ask whether an enstatite–oldhamite assemblage is consistent with the spectrum of Kamo‘oalewa both with and without the weak band near 0.93 µm. Table 1 gives the minerals and oxygen isotopes expected in a returned sample under each proposed origin.

## Results

### Spectral shape, brightness and the 2 µm band

Over 0.38–2.5 µm, spectra of enstatite meteorites and ordinary chondrites, and the mean spectrum of Xe-class asteroids (DeMeo et al., 2009), are comparably close to the spectrum of Kamo‘oalewa in shape, at a root-mean-square (rms) difference of 0.028–0.040 after normalization at 0.9 µm (Fig. 1; Extended Data Table 1). The uncertainties of the spectrum of Kamo‘oalewa alone would give an rms of 0.026 against a laboratory spectrum of identical shape, so no one of them can be named the closest (Methods).

Most of the spectra closest to Kamo‘oalewa in shape reflect less than 0.318 at 0.56 µm, the laboratory reflectance we take to correspond to the lower limit of its modeled albedo, and are therefore too dark (Fig. 2; Methods). Three of them are bright enough, two of aubrite powders and one of enstatite separated from an aubrite (Extended Data Table 1).

No spectrum of a whole-rock enstatite chondrite is bright enough (Table 2). All 36 ordinary chondrite spectra that are bright enough have a 2 µm band, and their bands near 1 µm are 13.2% deep or more. Kamoʻoalewa is predicted to retain only a thin layer of loose grains, or regolith (Ren et al., 2026), so a rock surface is the nearest laboratory form for it (Methods). Among rock surfaces, 13 aubrite spectra, from five meteorites, are bright enough; none has a 2 µm band, and 12 of them have at most a weak band near 1 µm, 4.5% deep or less (Methods; Extended Data Fig. 1). At the best-fit albedo, no aubrite rock surface is bright enough (Methods). None of the 23 lunar rock-surface spectra that are bright enough, from 11 samples, has both no 2 µm band and at most a weak band near 1 µm. Of the rock surfaces that meet all three criteria (bright enough, no 2 µm band, and at most a weak band near 1 µm), the closest to Kamoʻoalewa in shape is a spot on the Peña Blanca Spring slab, at rms 0.051. Among powders, the three criteria do not separate aubrites from lunar material: eight lunar spectra meet all three, the closest of them to Kamoʻoalewa in shape at rms 0.049, against 0.034 for the closest of the aubrites (Table 2).

## The band near 1 µm reported for Kamoʻoalewa

Sharkey et al. (2026) report a faint band in the JWST spectrum, at 0.93 ± 0.01 µm with a depth of 3.0 ± 0.5%. A band 3% deep is near the quoted uncertainties of the JWST spectrum: in our test, such a band, injected at 0.93 µm into a smooth curve fitted to the JWST spectrum outside the band, was detected in at most 32% of trials with noise at those uncertainties. At the smaller point-to-point scatter of the spectrum, the band is recovered against only four of the 79 baselines (continua) we tested, and each places its minimum outside the window fixed before the test, so we count no band (Supplementary Note 1). Zhang et al. (2026), re-analyzing the ground-based spectrum, found a band at 1.001 ± 0.028 µm, 15.7 ± 2.1% deep, which is inconsistent with the JWST spectrum.

Enstatite meteorites and lunar material cannot be told apart by band center and depth alone (Fig. 3; Methods). Nine laboratory spectra are bright enough and also have a band close in center and depth to the band reported from JWST. The only rock surfaces among the nine are three spots on slabs of the Peña Blanca Spring and Norton County aubrites, and they include the spot closest to Kamoʻoalewa in shape; the others are powders of aubrites, of Apollo 16 soils and of an enstatite–oldhamite mixture (Methods).

## Oldhamite in a nearly FeO-free enstatite

In the RELAB spectra of the mixing series of Burbine et al. (2002), adding 5 wt% natural oldhamite from the Norton County aubrite to the nearly FeO-free enstatite of the Peña Blanca Spring aubrite makes the weak band of the enstatite near 1 µm three times as deep and moves it about 40 nm longer, measured against a straight-line continuum (Fig. 4; Methods). Synthetic CaS has no band near 0.95 µm (Izawa et al., 2013; Helbert et al., 2013; Markus et al., 2024), whereas the natural oldhamite separate from the Norton County aubrite carries one (Burbine et al., 2002).

# Discussion

The spectral case for a lunar origin was made from the steeply red ground-based near-infrared colors, which Sharkey et al. (2021) found closest to the 20–45 µm fraction of the Apollo 14 soil 14163, whose visible reflectance is near 0.1, and took to imply extensive space weathering. The JWST spectrum is less red, the modeled albedo is at least 0.36, and Sharkey et al. (2026) found the infrared colors of Kamoʻoalewa unlike those of space-weathered lunar silicates. The JWST spectrum also has no 2 µm band, which lunar pyroxenes have, and Jiao et al. (2024) note that the wall and rim of Giordano Bruno, their proposed source crater, have a pyroxene composition. Ejecta from Giordano Bruno would also most likely have left the Moon fresh rather than mature (space-weathered). Lunar soil matures only within about a millimeter of the surface (Morris, 1978), whereas Kamoʻoalewa, 18 ± 2 m across (Sharkey et al., 2026), would be a block mostly from far below that depth. A mature lunar spectrum would then need either space weathering of Kamoʻoalewa itself since the crater formed, 1–10 million years ago (Jiao et al., 2024), or a block of soil that had already matured and was later compacted into rock (a regolith breccia).

Immature lunar soil is not a better candidate than aubrite: the immature highland soil 61221 is, unsieved, the closest in shape and the brightest of the seven Apollo soils, but it has a 2 µm band. The <10 µm fraction of soil 61221 has no 2 µm band, but lies farther from Kamoʻoalewa in shape, at rms 0.059 and 0.060, than the aubrite powders in Extended Data Table 1, and Kamoʻoalewa is predicted to have lost grains that fine (Ren et al., 2026). As rock surfaces, every lunar spectrum compared is too dark, has a 2 µm band or has more than a weak band near 1 µm (Table 2). The closest bright lunar rock surface in shape, a chip of anorthosite, a rock made mostly of plagioclase, from the Apollo 16 rock 61016 at rms 0.074, has a 2 µm band 2.5% deep, or none when the line for the band is drawn from 1.15–1.25 µm (Methods). Shocked anorthosite, which Donaldson Hanna et al. (2014) list among the possible sources of featureless spectra in the lunar highlands, is harder to exclude from spectra than lunar soil, because plagioclase has no 2 µm pyroxene band. Shocked lunar anorthosite has been measured as a rock surface: RELAB records the chip of 61016 as ferroan anorthosite, and almost all the plagioclase in the anorthosite of 61016 is now maskelynite, plagioclase made glassy by shock, or plagioclase glass (Meyer, 2009). The two spectra of the chip that are bright enough have bands near 1 µm 8.8% and 13.7% deep, against the 3.0% that Sharkey et al. (2026) report for Kamoʻoalewa. Lunar plagioclase is harder to exclude as a powder: a powder of anorthosite from 61016 and two of plagioclase separated from a lunar troctolite and a lunar soil meet all three criteria, at rms 0.087–0.097. Powdered maskelynite separated from the highland norite 78235 and from the lunar meteorite Miller Range 05035 lies far from Kamoʻoalewa in shape, at rms 0.18–0.23 (Supplementary Note 3). In a returned sample, lunar highland material would be distinguished from an enstatite–oldhamite assemblage by its abundant calcic plagioclase and by the absence of oldhamite (Table 1).

A launch from the Moon must also fit the near-Earth population. Jiao et al. (2024) estimate that the formation of Giordano Bruno, 1–10 million years ago, launched 100–400 fragments larger than 36 m, of which 0.3–1 on average would be Earth co-orbitals, and that only about 18% survive to 10 million years. Near-Earth asteroids are instead resupplied from the main belt: for bodies 30–100 m across, larger than Kamoʻoalewa,

Fenucci et al. (2026) expect 1.23 ± 0.13 Kamo‘oalewa-like objects from the main belt at any time, and 0.042 from Giordano Bruno in the best case. By these estimates the main belt, with asteroids of every type counted, is a likelier source than the Moon. E-types would have to supply more than about 3% of the main-belt estimate to exceed the best case for Giordano Bruno, and they are estimated to make up 2.5 ± 1.7% of a spectroscopic sample of near-Earth asteroids (Devogèle et al., 2019), so from these estimates we cannot say which is the likelier source, an E-type asteroid or lunar ejecta. Fine powders of lunar soil, impact melt and plagioclase can be as bright as aubrite powders and have bands as weak, so a cover of fine dust on Kamo‘oalewa would weaken our comparison. From the spectra and the albedo, we consider a lunar origin possible but less likely than an aubrite-like one.

In the laboratory comparison of Zhang et al. (2026), laser-irradiated LL-chondrite powder falls within the 1σ range of the band center and depth they found in the ground-based spectrum. Space weathering of an ordinary-chondritic surface would have to suppress the 2 µm band, which the JWST spectrum lacks (Sharkey et al., 2026), and weaken the band near 1 µm without darkening the surface. The band near 1 µm of the RELAB ordinary chondrites, measured against the convex hull, is a median 5.7 times as deep as the band Sharkey et al. (2026) report from JWST against their own continuum (Fig. 3; Methods). Twelve samples of ordinary chondrites in RELAB were measured before and after irradiation with a laser (Supplementary Note 2): the band near 1 µm became shallower in most of the samples, and every sample was too dark after the last dose, nine of the twelve before it as well. In the laser irradiation of LL-chondrite powder by Zhang et al. (2026), the band depth near 1 µm, measured against their own continuum, fell by a factor of two, and the reflectance at 0.55 µm from 0.30 to 0.09. Thus, none of the ordinary chondrites irradiated in these experiments combines the weak band of Kamo‘oalewa with its brightness.

An aubrite-like surface is consistent with the spectrum of Kamo‘oalewa whether the band near 0.93 µm reported by Sharkey et al. (2026) is real or an artifact. If it is an artifact, aubrites can be relatively featureless: Burbine et al. (2002) found the spectra of two aubrites, and of an enstatite crystal from a third, to be so, and aubritic enstatite holds only about 0.05 wt% FeO on average (Keil, 2010). If it is real, aubrites can have one as well: spots on slabs of the Peña Blanca Spring and Norton County aubrites have bands near the JWST values (Fig. 3). Sharkey et al. (2026) suggested that oldhamite could move the band of aubritic enstatite, typically centered at 0.89–0.91 µm, to the longer wavelength of Kamo‘oalewa, and 5 wt% natural oldhamite, more than most aubrites hold (Keil, 2010), deepens the weak band of a nearly FeO-free enstatite and moves it from 0.885 to 0.924 µm (Fig. 4). The E-type asteroids (434) Hungaria and 2023 $DZ_2$ carry weak bands centered at 0.928 ± 0.012 µm (Reddy et al., 2016) and 0.927 ± 0.017 µm (Cantillo et al., 2026), close to the 0.93 ± 0.01 µm reported for Kamo‘oalewa (Fig. 3).

The closest aubrites and enstatite chondrites are equally close to Kamo‘oalewa in shape, but only aubrites are bright enough, a third of their rock surfaces and most of their powders (Table 2); every enstatite chondrite compared is too dark, probably because its metal and sulfide are fine grained (McCoy et al., 1995). The only bright spectra of enstatite-chondrite material are of separates of the Happy Canyon impact melt from which the opaque minerals were removed. Most aubrites hold only trace amounts to about 1 vol% each of metal and troilite (FeS; Keil, 2010). Shock that disperses metal and sulfide, as it did in the Chelyabinsk chondrite (Reddy et al., 2014), would darken an enstatite chondrite and an aubrite alike.

The slope, the high albedo and the missing 2 µm band of Kamoʻoalewa are consistent with an aubrite-like surface without space weathering. Ma et al. (2026) describe a broad, shallow absorption between 1.2 and 2.1 µm that they find in neither aubrites nor anorthite; we measure it at 1.8 ± 0.4% deep, and few bright laboratory spectra of any kind have it as deep (Methods).

Aubrites have long been linked to the bright E-type asteroids, common in the Hungaria region of the inner main belt (as reviewed by Greenwood et al., 2017), and Fornasier et al. (2007) found a dynamical pathway from the orbit of the E-type (2867) Steins to Earth-crossing orbits like that of (3103) Eger, a proposed immediate source body of the aubrites (Keil, 2010). If Kamoʻoalewa is aubrite-like, it may be a fragment of a differentiated body melted from material that formed within about 1 AU of the Sun (Keil, 2010), delivered to near-Earth space from the main belt, and isotopically like the material from which Dauphas (2017) infers the Earth accreted.

An enstatite–oldhamite assemblage such as an aubrite is most consistent with Kamoʻoalewa. Aubrite-like and lunar materials are so close in oxygen isotope composition, possibly because they formed from a common isotopic reservoir (Dauphas, 2017), that in the sample brought to Earth by Tianwen-2 it would be best to discriminate them by their mineralogy (Greenwood et al., 2018; Table 1). Aubrite-like material would contain nearly FeO-free enstatite and sulfides of elements that elsewhere form silicates and oxides, oldhamite among them (Keil, 2010; Burbine et al., 2002), and aubrites and lunar meteorites plot apart in bulk Mg/Si against Al/Si (Burbine et al., 2002). Oldhamite is not known to us from any lunar rock. However, oldhamite is readily hydrolyzed by water condensed from moist air (Okada et al., 1981). Kołodziej et al. (2026) found incipient alteration along the grain boundaries and rims of oldhamite in an aubrite recovered from a cold, wet fall site, and Dai et al. (2024) state that oldhamite dissolves in water and could be lost even in sample cleaning. Oldhamite in a sample brought to Earth would therefore be best preserved if the sample were kept and opened in a dry, inert atmosphere and cleaned without water.

## Methods

### Spectra compared

We compared 1894 reflectance spectra with the spectrum of Kamoʻoalewa over 0.38–2.5 µm, each measurement counted once (Supplementary Table 1). The spectra are of aubrites and enstatite chondrites and of separates, fractions and laboratory mixtures prepared from them; of troilite (FeS), alabandite (MnS) and terrestrial enstatite; of seven Apollo soils and of 1028 other lunar soils, rocks and meteorites; and of ordinary chondrites. The spectra also include two asteroid references: the Bus–DeMeo Xe-class mean and the spectrum of the E-type asteroid (64) Angelina from the second phase of the Small Main-Belt Asteroid Spectroscopic Survey (Bus and Binzel, 2002). Of the spectra compared, three are from Wagner et al. (1987); they end at 1.8 µm and were compared over 0.38–1.8 µm. Wagner et al. (1987) measured them at 30° incidence and 30° observation and scaled each spectrum to its normal albedo at 0.554 µm, so the brightness we take for each is on the scale of its normal albedo. The spectrum of (64) Angelina was compared over 0.435–0.925 µm. The spectra reported here for the first time were measured at the Centre for Terrestrial and Planetary Exploration (C-TAPE), University of Winnipeg, with an Analytical Spectral Devices FieldSpec Pro over 0.35–2.5 µm at 30° incidence and 0° emission, relative to Spectralon. On slabs, which were compared as well as powders, the spot measured was about 5 mm across, on faces left smooth by wire-saw cutting and not polished, except that nine of the 21 spots on the Norton County slab are on its exterior. Spectra from RELAB, that of the Apollo 14 soil 14163 among them, were measured on its bidirectional spectrometer at Brown University (Pieters and Hiroi, 2004), and the other Apollo soils at C-TAPE (Izawa et al., 2014); the synthetic CaS shown beside the enstatite–oldhamite mixing series of Burbine et al. (2002) was measured at the University of Winnipeg with an Analytical Spectral Devices FieldSpec Pro HR at 30° incidence and 0° emission, relative to Spectralon, in a glovebox under dry nitrogen (Izawa et al., 2013). The 619 ordinary chondrite spectra comprise every RELAB measurement of an ordinary chondrite over at least 0.4–2.4 µm with absolute reflectance except those of thin sections, and also the C-TAPE spectra of Cherokee Springs; no other selection was made. The spectra of enstatite meteorites include every RELAB measurement of an aubrite or an enstatite chondrite over at least 0.4–2.4 µm except those of thin sections. Processed copies of one measurement are counted once, and averages of spectra that are themselves compared are left out. The other lunar spectra comprise every RELAB measurement of a returned lunar sample or a lunar meteorite at 30° incidence and 0° emission over at least 0.4–2.4 µm, and the C-TAPE spectra of lunar rocks and lunar meteorites, less any repeating a spectrum already compared. Cuttings from the sawing of two lunar meteorites, Northwest Africa (NWA) 11182 and NWA 12593, were not compared, because they may hold metal from the saw blade. Six spectra of two lunar meteorites, NWA 11228 and NWA 11303, were not compared: they share narrow features near 1.1, 1.3 and 2.2 µm that none of the other spectra has, so they are probably of terrestrial weathering products or contamination rather than lunar material; they are also far brighter than every other spot on either meteorite. One of them, a spot on NWA 11228, would otherwise be the only lunar rock surface to meet the three criteria set out below. Spectra of terrestrial plagioclase were not compared. The closest of them to Kamo‘oalewa in shape is of plagioclase from the Manicouagan impact structure, Canada (Grieve, 2006). Plagioclase in anorthosite from near that structure is $An_{50–52}$ (50–52 mol% of the calcium end-member, anorthite; Reitze et al., 2021), whereas the normative plagioclase of the feldspathic lunar meteorites, which sample the lunar highlands, averages $An_{95–97}$ (Korotev et al., 2003). Of the 38 spectra of terrestrial plagioclase left out, 27 would meet the three criteria set out below. Plagioclase and maskelynite separated from lunar samples are among the lunar spectra compared. One spectrum of the <10 µm fraction of the Apollo 16 soil 61221 was not compared, because two other spectra of the same powder agree with each other and not with it; it lies at rms 0.031 and would meet the three criteria. Supplementary Note 3 gives the values for the terrestrial plagioclase and for soil 61221. We took the class of each meteorite from the Meteoritical Bulletin Database (2026), because the RELAB index displaces the classes of one series of 54 specimens (TB-MDD-204 to TB-MDD-257) by three rows. The Meteoritical Bulletin Database (2026) lists Almahata Sitta as an anomalous ureilite; we count the twelve spectra of its four fragments that RELAB records as enstatite chondrites (#16, #41, #1002 and #2012) among the enstatite chondrites. The three spectra of #16 have a 2 µm band 4–5% deep and a band near 1 µm 14–23% deep, which may come from ureilitic material in the fragment. We took the form of a RELAB sample, powder or rock surface, from the note recorded with its measurement where that note and the index disagree. The chondritic inclusions of the Cumberland Falls aubrite are not counted among the enstatite meteorite spectra: they are not aubrite, and are probably fragments of a reduced ordinary chondrite that struck the aubrite parent body (Rubin, 2010). Of the aubrite powders in Extended Data Table 1, the Peña Blanca Spring enstatite, Yamato 793592 and Miller Range 13004 are powders of <125 µm, and the Norton County powder is unsorted, its grain size not recorded; a second spectrum of that powder lies at rms 0.056.

Kamoʻoalewa is about 18 m across and rotates once in about 28 minutes (Sharkey et al., 2026), and a small, fast-rotating body is predicted to retain only a thin regolith, less than a millimeter to several centimeters thick and depleted in grains finer than 100 µm (Ren et al., 2026). Images of Kamoʻoalewa taken from distances of about 300 m to 34 m show cracks and clasts set in the rock (China National Space Administration, 2026), and we see no continuous cover of loose material in them, though a layer of dust too thin to resolve may be present. We therefore regard a rock surface as the nearest laboratory form available for it. Spectra of thin sections, which include light transmitted through the section, were not compared.

## Spectrum of Kamoʻoalewa

The visible spectrum of Kamoʻoalewa used here is the processed Large Binocular Telescope (LBT) spectrum of Sharkey et al. (2021), and its near-infrared spectrum is the averaged JWST Near Infrared Spectrograph spectrum underlying Sharkey et al. (2026), without thermal correction; both carry per-point uncertainties and were provided by B. N. L. Sharkey. Thermal emission contributes to the JWST spectrum beyond about 4.5 µm (Sharkey et al., 2026), and no wavelength beyond 2.5 µm is used here. Where the LBT and JWST spectra overlap, the JWST spectrum scaled to the LBT spectrum by one fitted factor departs from it by a root-mean-square fractional residual of 0.037, no more than the 0.038 expected from the stated uncertainties of the LBT spectrum alone. The LBT and JWST spectra were each normalized at 0.9 µm and joined, with every point of both retained where they overlap. Longward of the LBT spectrum, the joined spectrum is the JWST spectrum alone; the ground-based near-infrared measurements of Sharkey et al. (2021), a spectrum over 0.95–1.25 µm and, beyond it, broadband colors too coarse to test for a 2 µm band, are not part of the comparison, which uses the JWST spectrum over these wavelengths. The Bus–DeMeo Xe-class mean spectrum (DeMeo et al., 2009) was compared in the same way, as an asteroid reference. Some E-type asteroids, (64) Angelina among them, have a band near 0.49 µm that has been attributed to oldhamite (Burbine et al., 2002; Gaffey and Kelley, 2004) or to titanium-bearing pyroxene (Shestopalov et al., 2010). We cannot tell from its visible spectrum whether Kamoʻoalewa has this band: at the uncertainties of that spectrum it would have to be about 11% deep to be detected, and that of Angelina is 6% deep (Supplementary Note 1).

## Spectral shape

We measured how closely each spectrum follows the shape of the spectrum of Kamoʻoalewa as the root-mean-square difference (rms) between the two after both were normalized to unity at 0.9 µm, the wavelength at which the LBT and JWST spectra of Kamo‘oalewa were joined, so that materials of very different brightness and band contrast are compared in shape. Each compared spectrum was interpolated onto the asteroid's wavelengths within its own measured range, without extrapolation, and the rms was computed at those wavelengths within 0.38–2.5 µm. The rms therefore depends on shape and spectral slope, and is independent of brightness. Two spectra of one powder of the EL6 chondrite Daniel's Kuil, one of them in Extended Data Table 1, differ in rms by 0.038, more than the whole range of Extended Data Table 1, so no one spectrum there can be named the closest. Six spots on the one Peña Blanca Spring slab span rms 0.051–0.187, so we take closeness in shape as support and rest the comparison on brightness and the two bands. Normalized at 0.55 µm instead of 0.9 µm, the closest of the rock surfaces that are bright enough, without a 2 µm band and with at most a weak band near 1 µm is a spot on the Norton County slab, at rms 0.067. The 619 ordinary chondrite spectra have a median rms of 0.117, and the enstatite meteorite spectra a median of 0.074.

## Brightness

We took the brightness of each laboratory spectrum as its reflectance at 0.56 µm, measured at the viewing geometry of its laboratory (Supplementary Table 1). Sharkey et al. (2026) modeled the thermal emission of Kamo‘oalewa and found a visible geometric albedo of 0.59 as their best fit, with a lower limit of 0.36 for fits at the largest beaming parameter their prior allowed. Sharkey et al. (2026) separated the thermal emission of Kamo‘oalewa from its reflected light by extrapolating its irradiance spectrum, a step they describe as a major assumption. A laboratory reflectance at one wavelength and one viewing geometry is not a geometric albedo, and the two are set side by side for comparison only. A geometric albedo refers to zero phase angle, and Beck et al. (2012) estimated, from measurements at phase angles of 3° and more, the reflectance of eight meteorites at zero phase to exceed that at a phase angle of 30° by 0.0418 on average at 0.65 µm. We subtracted the difference rather than dividing by a ratio because Beck et al. (2012) found that the increase does not depend on reflectance. Correcting for phase angle only, we therefore take laboratory reflectances of 0.318 and 0.548 at 0.56 µm to correspond to the lower limit and the best fit of the modeled albedo, and in what follows call a spectrum bright enough for Kamo‘oalewa when it reflects at least 0.318 at 0.56 µm, and too dark when it reflects less. Every compared spectrum with a reflectance at 0.56 µm is plotted in Fig. 2, and none is selected or dropped by its brightness. The Bus–DeMeo Xe-class mean and the spectrum of (64) Angelina are known only in normalized form and have no reflectance. We mark spectra with a reflectance below 0.10 at 0.56 µm, because a small error in the zero level of reflectance changes the depth of a band most in the darkest spectra; none is dropped.

## The 2 µm band

We tested each spectrum for a 2 µm band, which iron-bearing pyroxene produces and which the JWST spectrum of Kamo‘oalewa lacks (Sharkey et al., 2026). The band depth is 1 minus the ratio of the mean reflectance at 1.85–2.05 µm to a straight line drawn between the mean reflectances at 1.45–1.55 and 2.4–2.5 µm. The depth is an average over 1.85–2.05 µm, so a narrow band of molecular water near 1.9 µm adds little to it: the Yamato 793592 aubrite powder, which carries such a band, has no 2 µm band by this measure. Measured in the same way, the JWST spectrum gives −2.1 ± 0.4%, where a negative depth means no band. We count a spectrum as having a 2 µm band when its depth is at least 1.3%, three times the 0.44% uncertainty of the depth measured on the JWST spectrum. The line starts near 1.5 µm because the reflectance of pyroxene peaks there, between its two bands. Drawn from 1.15–1.25 µm instead, it gives $-1.7 \pm 0.4\%$ for the JWST spectrum, again no band. The broad absorption between 1.2 and 2.1 µm (Discussion) was measured in the same way, from the mean reflectance at 1.5–1.8 µm against a line between the means at 1.15–1.25 and 2.1–2.2 µm. Only one bright aubrite spectrum has it as deep as the JWST spectrum, and that one is far from Kamoʻoalewa in shape (rms 0.158); the Peña Blanca Spring spot closest in shape has it at 1.4%, within the uncertainty. Among the bright lunar spectra, seven of 174 have it as deep, all far from Kamoʻoalewa in shape (rms above 0.24), and no bright ordinary chondrite spectrum has it. The Peña Blanca Spring spot at rms 0.051 has a 2 µm band 0.6% deep, below the threshold of 1.3% but above the 0.5% the threshold would be at the measured noise of the JWST spectrum; at that threshold the closest bright rock surface without the band is another spot on the same slab, at rms 0.062 (Supplementary Note 1).

## Band parameters near 1 µm

Continua were removed with an upper convex hull over each spectrum up to 2.5 µm, the end of the range over which the spectra are compared; the band center is the minimum of a cubic fitted within ±50 nm of the lowest continuum-removed point within 0.8–1.1 µm, and the band depth is 1 minus the continuum-removed reflectance at its lowest point. We call the band near 1 µm weak when its depth is at most 4.5%: the 3.0% that Sharkey et al. (2026) report for Kamoʻoalewa against their own continuum, plus three times its uncertainty of 0.5%. We chose this limit after seeing the spectra, so this section also gives the counts for limits of 3.5% and 6%. A spectrum meets all three criteria when it reflects at least 0.318 at 0.56 µm, has no 2 µm band and has at most a weak band near 1 µm. With a limit of 3.5% for the band near 1 µm, 11 of the aubrite spectra would remain, and with 6%, 12; no lunar spectrum would remain under either. When the line for the 2 µm band is drawn from 1.15–1.25 µm, 10 aubrite spectra and no lunar one meet all three criteria. Moving the brightness limit changes the aubrite counts, and no lunar rock surface meets the other two criteria at any limit tested: with a limit of 0.25, 20 of 21 aubrite spectra do and none of 51 lunar spectra, and with 0.43, three of three and none of eight. At 0.548, the laboratory reflectance taken to correspond to the best-fit albedo, no aubrite rock surface is bright enough, and none of the three lunar ones that are meets the other two criteria. None of the RELAB spectra tested of eucrites, howardites, diogenites, mesosiderites, brachinites, acapulcoites and lodranites meets all three criteria; the few spectra of other classes that do are given in Supplementary Note 4. Band values of the enstatite–oldhamite mixing series of Burbine et al. (2002) in Fig. 4 are measured against a straight-line continuum tied at 0.75 and 1.4 µm, with the minimum sought within 0.8–1.1 µm; those in Fig. 3, and those set beside published asteroid band parameters, against the convex hull. Supplementary Note 1 describes our test of the JWST spectrum for the band near 0.93 µm reported by Sharkey et al. (2026).

Against the convex hull, 76 laboratory spectra lie within three standard deviations in band center and a factor of 1.5 in band depth of the JWST values, of which fourteen are below 0.10 at 0.56 µm, where band depths are less certain (hollow in Fig. 3). Of the 76 spectra near the JWST values, 24 are of enstatite meteorites or of laboratory mixtures containing them (eight below 0.10), three are ordinary chondrite spectra (two below 0.10), one is of a chondritic inclusion of the Cumberland Falls aubrite (below 0.10), one is of synthetic carlsbergite (CrN), a reduced phase not compared in shape (below 0.10), and 47 are lunar spectra (two below 0.10). Of the 76 spectra near the JWST values, nine are bright enough: powders of three Apollo 16 soils, powders of the Bishopville and Allan Hills A78113 aubrites, the mixture of Peña Blanca Spring enstatite with 5 wt% oldhamite, and three spots on slabs of the Peña Blanca Spring and Norton County aubrites. Within three standard deviations in band center and a factor of 1.5 in band depth of the ground-based values lie 727 spectra (170 below 0.10), of which 335 are ordinary chondrite spectra (36 below 0.10) and 377 are lunar spectra (126 below 0.10). Of the 613 RELAB ordinary chondrite spectra in Fig. 3, 81 are below 0.10 at 0.56 µm.

### Use of a large language model

The Python code for these calculations and for the figures was written with the assistance of Claude (Anthropic; mainly Opus 4.8 to 5.5, July to December 2026) under the authors' direction, and its results were checked by the authors. M. R. M. Izawa drafted the text with Claude (Anthropic); the authors reviewed and revised it and take full responsibility for its content.

## Data availability

The reflectance spectra analyzed here were drawn from the RELAB spectral library, whose spectra are available from the NASA Planetary Data System Geosciences Node, and from the Centre for Terrestrial and Planetary Exploration (C-TAPE) at the University of Winnipeg, which has a public sample database (https://www.uwinnipeg.ca/c-tape/sample-database.html). The visible and near-infrared spectra of (469219) Kamo‘oalewa are those of Sharkey et al. (2021, 2026); the JWST observations are from program 8663 in the Mikulski Archive for Space Telescopes. The averaged JWST spectrum compared here was provided by B. N. L. Sharkey and is not deposited with this work. Supplementary Table 1 gives the sources of the spectra compared, by suite. The derived data supporting the results of this study, with a list of every spectrum compared and its source, are deposited at Zenodo (Izawa et al., 2026; doi:10.5281/zenodo.24966200).

## Code availability

The Python code for the calculations and figures is deposited with the derived data at Zenodo (Izawa et al., 2026; doi:10.5281/zenodo.24966200).

## Acknowledgments

We thank Benjamin N. L. Sharkey for providing the reduced Large Binocular Telescope visible spectrum and the averaged JWST near-infrared spectrum of (469219) Kamoʻoalewa compared here, from the observations he and his colleagues made of the asteroid. We thank T. J. McCoy for the Cherokee Springs sample (USNM 1319) and for comments on an earlier draft of this work. We thank W. F. Bottke for discussion of the dynamics of lunar ejecta and near-Earth asteroids. Several of the samples used in this study, and some of the spectral analysis methods, originate with Mike Gaffey (1945–2026), Chester Fritz Distinguished Professor of Space Studies Emeritus at the University of North Dakota, who was a colleague, mentor and friend to us all. He will be missed. We thank Kim Tait (Royal Ontario Museum) and the University of New Mexico for the generous loan of, and access to, a number of enstatite meteorites. The measurements reported here for the first time were made at C-TAPE, which was established with funding from the Canada Foundation for Innovation, the Manitoba Research and Innovation Fund, and the Canadian Space Agency. E. A. Cloutis and D. M. Applin were supported by the Natural Sciences and Engineering Research Council of Canada (grant RGPIN-2023-03413) and the Canada Foundation for Innovation and Research Manitoba (grants 1504 and 2450).

## Author contributions

M. R. M. Izawa: Conceptualization, Formal analysis, Investigation, Software, Visualization, Writing – original draft, Writing – review & editing.

J. M. Sunshine: Methodology, Writing – original draft, Writing – review & editing.

E. A. Cloutis: Resources, Writing – review & editing.

D. M. Applin: Investigation, Writing – review & editing.

## Competing interests

The authors declare there are no conflicts of interest for this manuscript.

# Tables

**Table 1.** Silicates, sulfides and metal, and oxygen isotopes expected in a returned sample of (469219) Kamoʻoalewa under each of its proposed origins.

| Proposed origin | Silicates | Sulfides and metal | Oxygen isotopes |
| --- | --- | --- | --- |
| Enstatite–oldhamite assemblage (aubrite-like) | Nearly FeO-free enstatite, about 0.05 wt% FeO on average (summarized by Keil, 2010) | Oldhamite and other sulfides of normally lithophile elements (Burbine et al., 2002); metal and troilite at trace levels to about 1 vol% (summarized by Keil, 2010) | Close to those of terrestrial and lunar rocks (Greenwood et al., 2017), and resolved from them in group means measured at high precision (Greenwood et al., 2018) |
| Lunar ejecta from Giordano Bruno | Highland material, rich in calcic plagioclase (Korotev et al., 2003); the crater lies in thorium-poor lunar highlands (Fritz, 2012) | Oldhamite not known from lunar rocks; sulfides only in trace amounts in lunar ferroan anorthosites (as summarized by Burbine et al., 2002) | Bulk averages practically indistinguishable from those of terrestrial rocks, though varying with lunar rock type (Cano et al., 2020), and close to those of aubrites (Greenwood et al., 2017) |
| Ordinary chondrite | FeO-bearing olivine and pyroxene (e.g., Reddy et al., 2014; Applin et al., 2025) | Metal and troilite (e.g., Reddy et al., 2014; Applin et al., 2025) | Far from those of terrestrial and lunar rocks and of aubrites (Greenwood et al., 2017) |

**Table 2.** Laboratory spectra of each material, those bright enough for Kamo‘oalewa (a reflectance of at least 0.318 at 0.56 µm), those of them without a 2 µm band, those of the last with at most a weak band near 1 µm (no deeper than 4.5%), and the lowest rms from the spectrum of Kamo‘oalewa among these (Methods). An em dash means that no spectrum qualifies. The aubrite powder not measured for the 2 µm band is the Bishopville spectrum of Wagner et al. (1987), which ends at 1.8 µm. “Aubrites” includes separates and opaque-depleted fractions of aubrites among the powders. Eighteen spectra are left out: two of laboratory mixtures, of enstatite with oldhamite and of aubrite with synthetic troilite, two of troilite and alabandite, and fourteen of terrestrial enstatite and of other meteorites. The two asteroid references, which have no laboratory reflectance, are not counted.

| Form | Material | Spectra | Bright enough | No 2 µm band | At most a weak band near 1 µm | Lowest rms |
| --- | --- | ---: | ---: | ---: | ---: | ---: |
| Rock surface | Aubrites | 39 | 13 | 13 | 12 | 0.051 |
| Rock surface | Enstatite chondrites | 26 | 0 | 0 | 0 | — |
| Rock surface | Ordinary chondrites | 95 | 3 | 0 | 0 | — |
| Rock surface | Lunar rocks and meteorites | 307 | 23 | 2 | 0 | — |
| Powder | Aubrites | 46 | 29 | 28 (of 28 measured) | 26 | 0.034 |
| Powder | Enstatite chondrites | 100 | 0 | 0 | 0 | — |
| Powder | Happy Canyon, opaque-free separates of an enstatite-chondrite impact melt | 3 | 3 | 3 | 3 | 0.075 |
| Powder | Ordinary chondrites | 524 | 33 | 0 | 0 | — |
| Powder | Lunar soils, rocks and meteorites | 734 | 151 | 54 | 8 | 0.049 |

# Extended Data

**Extended Data Table 1.** The spectra closest to (469219) Kamo‘oalewa in shape: every spectrum with an rms in the range 0.028–0.040 over 0.38–2.5 µm after both spectra were normalized at 0.9 µm, each measurement counted once (Methods). The rms of the Xe-class mean is over 0.45–2.45 µm, the range of that mean. The bound of 0.040 was set to hold the closest group, not by a gap in the values, which continue above it at the same spacing. Reflectance at 0.56 µm is the laboratory value at each laboratory's viewing geometry and is not a geometric albedo; an em dash marks a spectrum with no reflectance, a normalized mean. No significance attaches to the order of the rows (Methods). Gaffey powder marks a powder from the collection of M. J. Gaffey, now held at C-TAPE. A grain size after a name is that of the powder, as RELAB records it. Abbreviations in names: ALHA, Allan Hills A; EET, Elephant Moraine; LAP, LaPaz Icefield; LAR, Larkman Nunatak; LEW, Lewis Cliff; MIL, Miller Range; NWA, Northwest Africa; QUE, Queen Alexandra Range; Y, Yamato. Classes: EH and EL, enstatite chondrites high and low in total iron; E, an enstatite chondrite not assigned to either; E3-an, an anomalous enstatite chondrite of type 3; H and LL, ordinary chondrites high in total iron and low in total iron and metal; the number after a class is its petrologic type, from 3, the least heated, to 6, the most.

| Spectrum | Meteorite / object | Class | Group | rms (0.38–2.5 µm) | Reflectance at 0.56 µm |
|---|---|---|---|---:|---:|
| ALHA81021 | ALHA 81021 | EL6 | enstatite meteorite | 0.0279 | 0.13 |
| Xe mean | Bus–DeMeo Xe-class mean | Xe (Bus–DeMeo taxonomic mean) | Xe-class mean | 0.0283 | — |
| LAP02225 | LAP 02225 | EH impact melt | enstatite meteorite | 0.0287 | 0.13 |
| MJG190 | St. Mark's, spectrum 1 | EH5 | enstatite meteorite | 0.0307 | 0.10 |
| C1TB179 | LAR 12001, <125 µm | EH3 | enstatite meteorite | 0.0315 | 0.08 |
| MJG223 | Indarch | EH4 | enstatite meteorite | 0.0315 | 0.05 |
| C1MT123A | LEW 88180, <45 µm | EH5 | enstatite meteorite | 0.0323 | 0.08 |
| EET96135 | EET 96135 | EH4/5 | enstatite meteorite | 0.0338 | 0.08 |
| C1MT361A | LAP 10014, <25 µm | EL6 | enstatite meteorite | 0.0341 | 0.16 |
| MJG190 | St. Mark's, spectrum 2 | EH5 | enstatite meteorite | 0.0343 | 0.08 |

| **Spectrum** | **Meteorite / object** | **Class** | **Group** | **rms (0.38–2.5 µm)** | **Reflectance at 0.56 µm** |
| --- | --- | --- | --- | ---: | ---: |
| C1TB45 | Peña Blanca Spring enstatite | aubrite (enstatite separate) | enstatite meteorite | 0.0345 | 0.53 |
| C1MT129C | QUE 93372, <10 µm | EH5 | enstatite meteorite | 0.0350 | 0.13 |
| C1TB164 | EET 96299, <125 µm | EH4/5 | enstatite meteorite | 0.0350 | 0.08 |
| NWA717 | NWA 717 | EL6 | enstatite meteorite | 0.0354 | 0.16 |
| C1TB187 | MIL 07028, <125 µm | EH3 | enstatite meteorite | 0.0355 | 0.07 |
| C1MT361B | LAP 10014, 63–125 µm | EL6 | enstatite meteorite | 0.0359 | 0.13 |
| C1TB175 | LAR 06252, <125 µm | EH3 | enstatite meteorite | 0.0361 | 0.08 |
| C1TB173 | LAP 10014, <125 µm | EL6 | enstatite meteorite | 0.0369 | 0.18 |
| C1MT217 | Chelyabinsk dark lithology (chip C6) | LL5 | ordinary chondrite | 0.0378 | 0.07 |
| C1TB169 | LAP 02225, <125 µm | EH impact melt | enstatite meteorite | 0.0378 | 0.14 |
| MJG219 | Daniel's Kuil, spectrum 2 | EL6 | enstatite meteorite | 0.0379 | 0.14 |
| C1MT317B | Almahata Sitta #2012, 125–500 µm | E | enstatite meteorite | 0.0381 | 0.08 |
| MJG236 | Norton County (Gaffey powder) | aubrite | enstatite meteorite | 0.0383 | 0.39 |
| C2MP105 | Y-793592, <125 µm | aubrite | enstatite meteorite | 0.0389 | 0.47 |
| C1MT120A | EET 96135, <45 µm | EH4/5 | enstatite meteorite | 0.0390 | 0.08 |
| EET87746 | EET 87746 | EH4 | enstatite meteorite | 0.0393 | 0.06 |
| NCSLAB011 | Norton County slab, spot 7 (interior metal grain) | aubrite | enstatite meteorite | 0.0393 | 0.22 |

| **Spectrum** | **Meteorite / object** | **Class** | **Group** | **rms (0.38–2.5 µm)** | **Reflectance at 0.56 µm** |
| --- | --- | --- | --- | ---: | ---: |
| C1RS48 | Gorlovka slab | H3.7 | ordinary chondrite | 0.0393 | 0.08 |
| C1MT129D | QUE 93372, <5 µm | EH5 | enstatite meteorite | 0.0396 | 0.13 |
| MJG218 | Hvittis | EL6 | enstatite meteorite | 0.0396 | 0.16 |
| C1TB181 | LEW 87223, <125 µm | E3-an | enstatite meteorite | 0.0401 | 0.12 |
| C1TB194 | MIL 13004, <125 µm | aubrite | enstatite meteorite | 0.0402 | 0.22 |

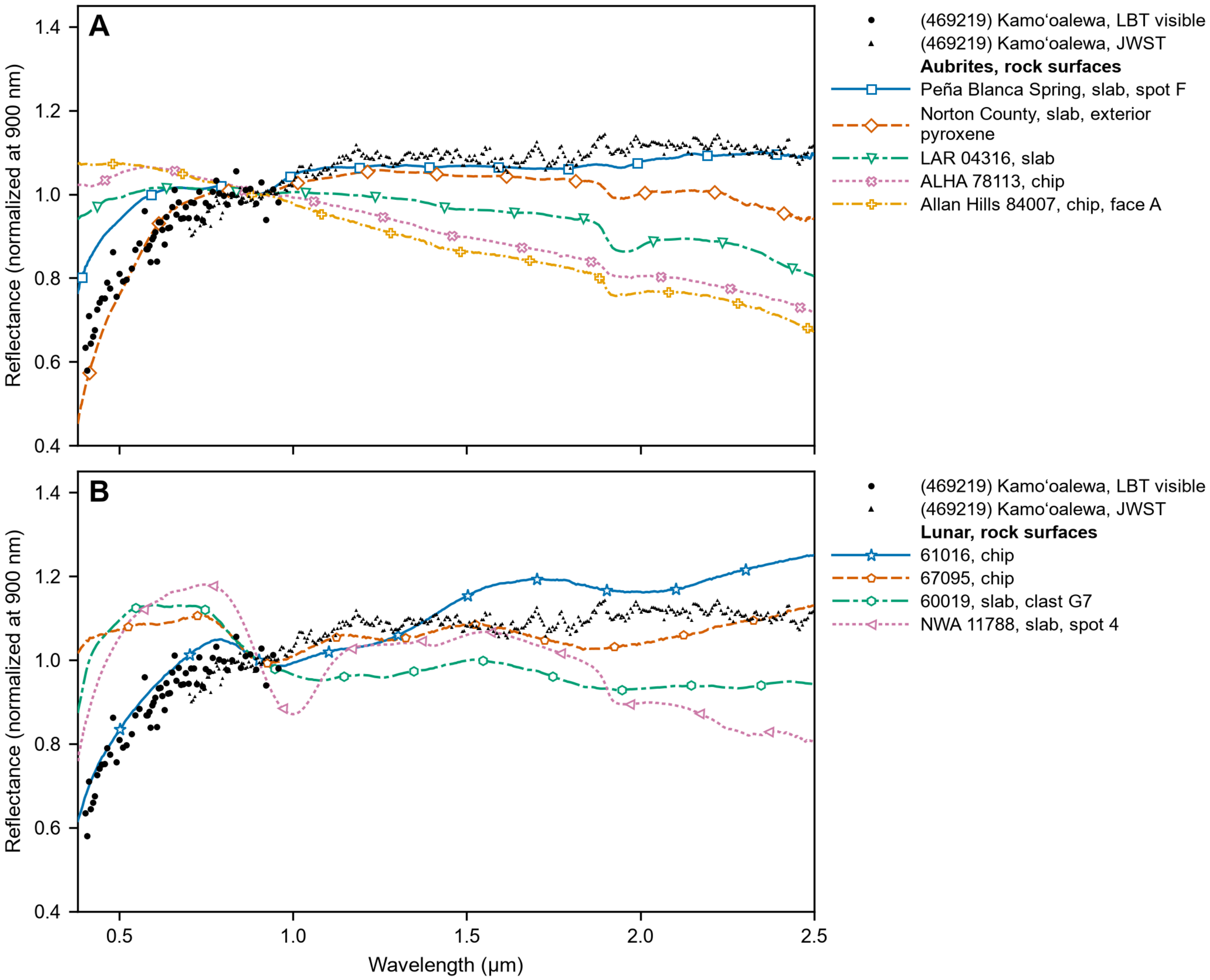

**Extended Data Fig. 1.** Rock-surface spectra beside (469219) Kamo‘oalewa, normalized at 0.9 µm; the points are the visible spectrum of Kamo‘oalewa from the Large Binocular Telescope (Sharkey et al., 2021) and its near-infrared spectrum from JWST (Sharkey et al., 2026). (A) For each of the five aubrites with a rock-surface spectrum that meets all three criteria (Methods), the one closest to Kamo‘oalewa in shape: a spot on the Peña Blanca Spring slab, with a reflectance of 0.32 at 0.56 µm and an rms of 0.051; the exterior pyroxene of the Norton County slab, 0.35 and 0.077; a slab of LAR 04316, 0.35 and 0.162; a chip of ALHA 78113, 0.43 and 0.227; and a chip of Allan Hills 84007, 0.38 and 0.254. (B) The four lunar samples whose bright rock surfaces are closest to Kamo‘oalewa in shape, one spectrum each, none of which meets all three criteria: a chip of anorthosite from the Apollo 16 rock 61016, 0.33 and 0.074, with a 2 µm band 2.5% deep and a band near 1 µm 8.8% deep; a chip of the glass-coated impact breccia 67095, 0.35 and 0.098, with bands 6.0% and 10.8% deep; a clast on a slab of the Apollo 16 rock 60019, 0.40 and 0.154, with bands 4.3% and 12.9% deep; and a spot on a slab of NWA 11788, 0.32 and 0.177, with bands 2.8% and 24.0% deep. Symbols identify each spectrum independently of color and mark no spectral feature.

# Figures

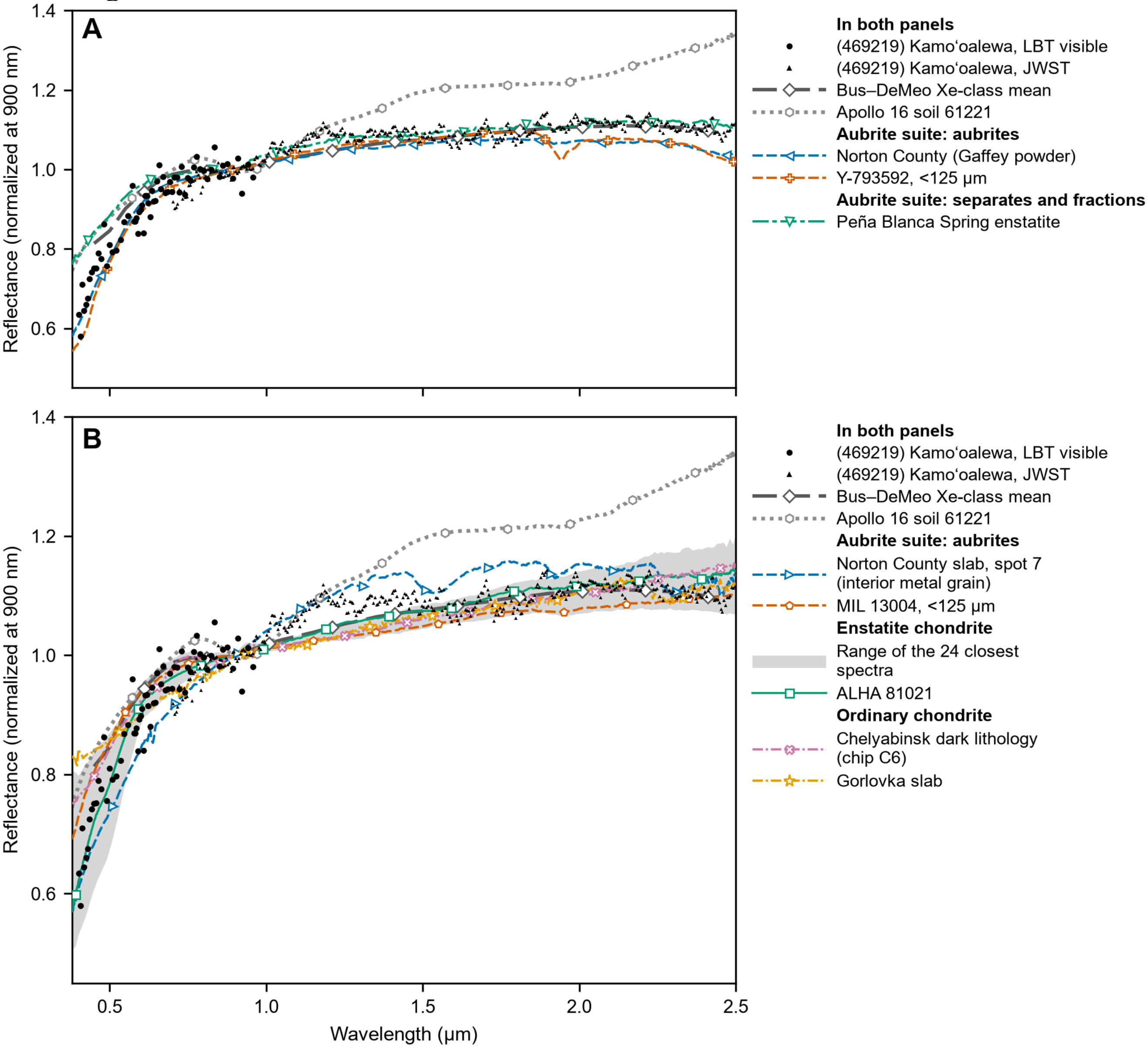

**Figure 1.** Spectra closest in shape to that of (469219) Kamoʻoalewa, normalized at 0.9 µm; the points are the visible spectrum of Kamoʻoalewa from the Large Binocular Telescope (Sharkey et al., 2021) and its near-infrared spectrum from JWST (Sharkey et al., 2026). (A) Spectra bright enough for Kamoʻoalewa, with a laboratory reflectance of at least 0.318 at 0.56 µm (Methods). (B) Spectra that are too dark. Both panels also show, for reference, the Bus–DeMeo Xe-class mean, which has no reflectance, and the closest of the seven Apollo soils, the immature highland soil 61221, which reflects 0.33. The gray envelope in B spans the range of reflectance, at each wavelength, of the 24 enstatite chondrite spectra of Extended Data Table 1, two of an impact melt of the EH group (enstatite chondrites high in total iron) among them; the line with symbols inside it is the one with the lowest rms, Allan Hills A81021 (ALHA 81021). Symbols identify each spectrum independently of color and mark no spectral feature.

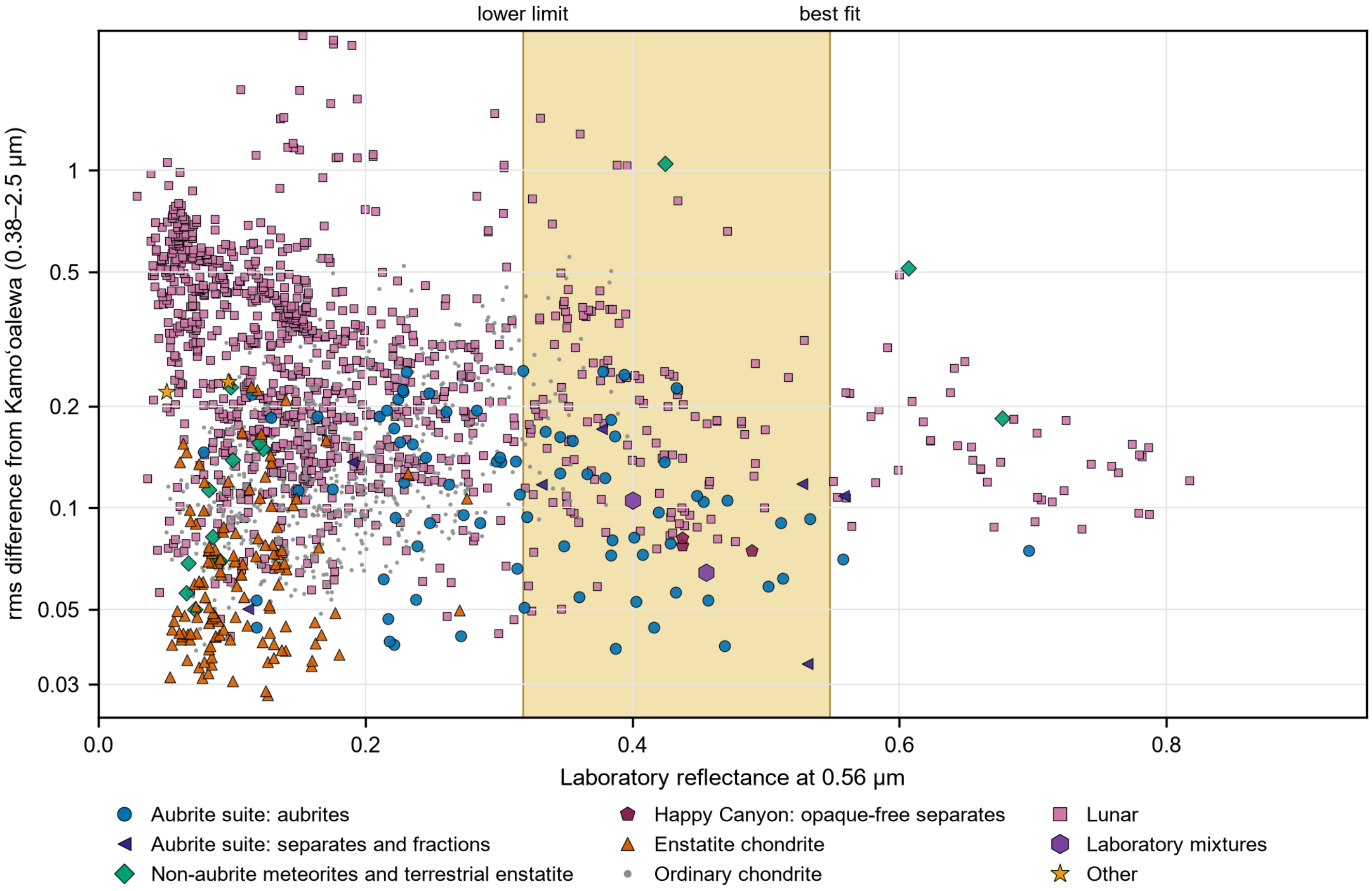

**Figure 2.** Root-mean-square (rms) difference from the spectrum of (469219) Kamo‘oalewa over 0.38–2.5 μm against laboratory reflectance at 0.56 μm, for every spectrum with a reflectance. The shaded band runs from 0.318 to 0.548, the laboratory reflectances taken to correspond to the lower limit (0.36) and the best fit (0.59), not an upper limit, of the modeled geometric albedo of Kamo‘oalewa (Sharkey et al., 2026; Methods). A laboratory reflectance is not a geometric albedo. “Aubrite suite: separates and fractions” holds separates and opaque-depleted fractions of aubrites; “Non-aubrite meteorites and terrestrial enstatite” holds, besides terrestrial enstatite, a chondritic inclusion of the Cumberland Falls aubrite, ungrouped enstatite achondrites and Al Haggounia 001; and “Other”, troilite and alabandite. The three spectra of Extended Data Table 1 that are bright enough reflect 0.39–0.53 at 0.56 μm. The Happy Canyon spectra, at 0.44–0.49, are of opaque-free separates of an enstatite-chondrite impact melt. The mixture of 95 wt% enstatite and 5 wt% oldhamite (Burbine et al., 2002) lies at 0.46 (rms 0.064), and the other laboratory mixture, of opaque-free Norton County aubrite, 45–90 μm, with 10 wt% synthetic troilite finer than 45 μm (Burbine et al., 2002; RELAB c1ea05), at 0.40 (rms 0.105).

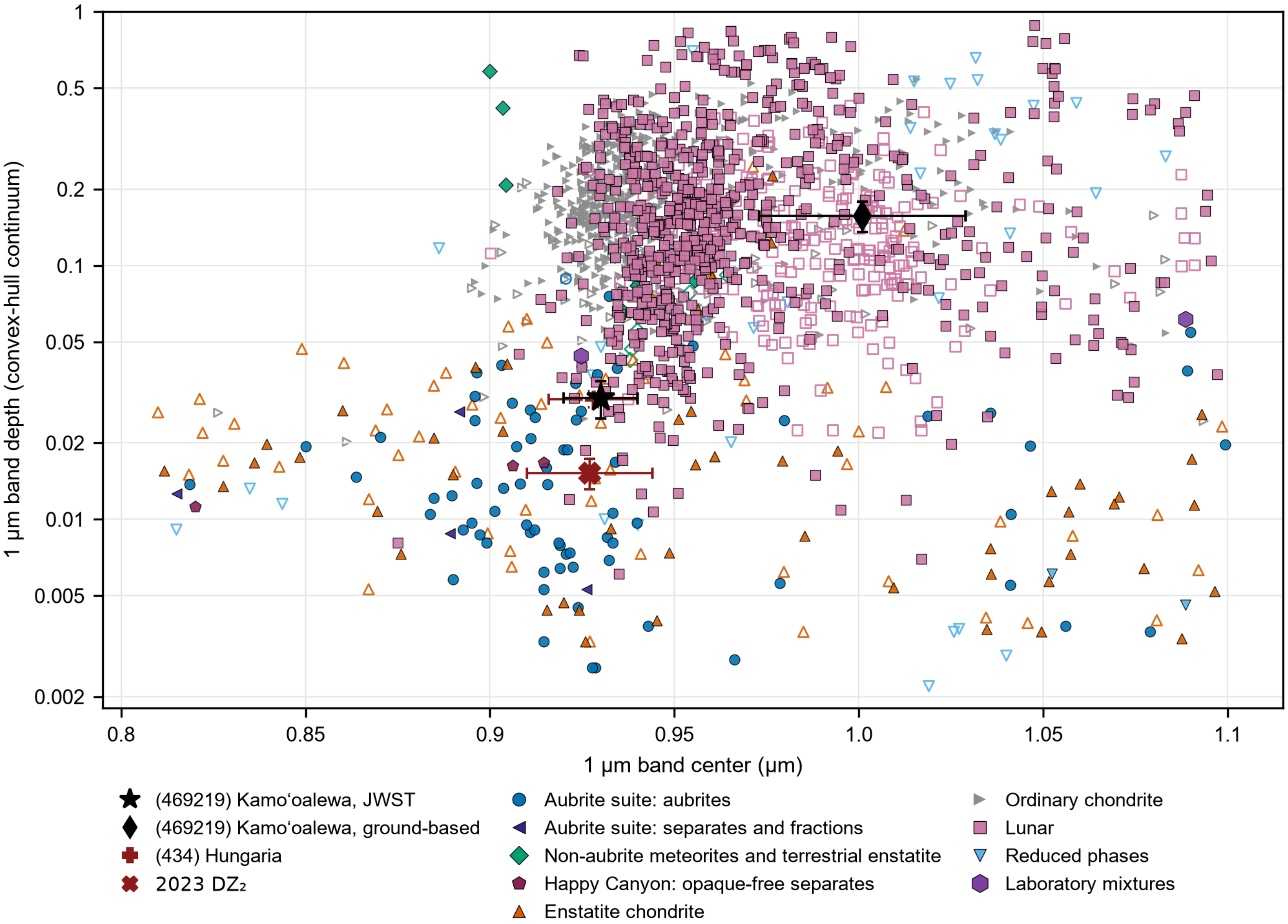

**Figure 3.** Band depth against band center near 1 µm, measured against the convex hull, for laboratory spectra, with published asteroid values. Each marker is one measurement: the 1816 laboratory spectra compared in shape (Supplementary Table 1) whose band center lies inside the 0.8–1.1 µm window rather than at its edge, among them 613 of the 616 RELAB ordinary chondrite spectra and the three C-TAPE spectra of Cherokee Springs, and 32 spectra of reduced phases, synthetic CaS among them, that were not compared in shape. For the shallowest markers the lowest point against the hull is not a band: the synthetic CaS marker, from a second spectrum of the sample in Fig. 4, lies at 1.089 µm and a depth of 0.005. Hollow markers have a laboratory reflectance at 0.56 µm below 0.10, at which band depths are less certain. The values of (469219) Kamoʻoalewa are those from JWST (Sharkey et al., 2026) and from the ground (Zhang et al., 2026); for (434) Hungaria the band center is from Reddy et al. (2016) and the depth from Cantillo et al. (2026), and both values of 2023 $DZ_2$ are from Cantillo et al. (2026). The asteroid values are as published, each measured against the continuum its authors chose, and were not remeasured against the convex hull. The plus of Hungaria, outlined in white, lies beneath the JWST star of Kamoʻoalewa, within its error bars. The laboratory mixtures are enstatite with 5 wt% oldhamite (Burbine et al., 2002) and, from the same study, opaque-free Norton County aubrite with 10 wt% synthetic troilite.

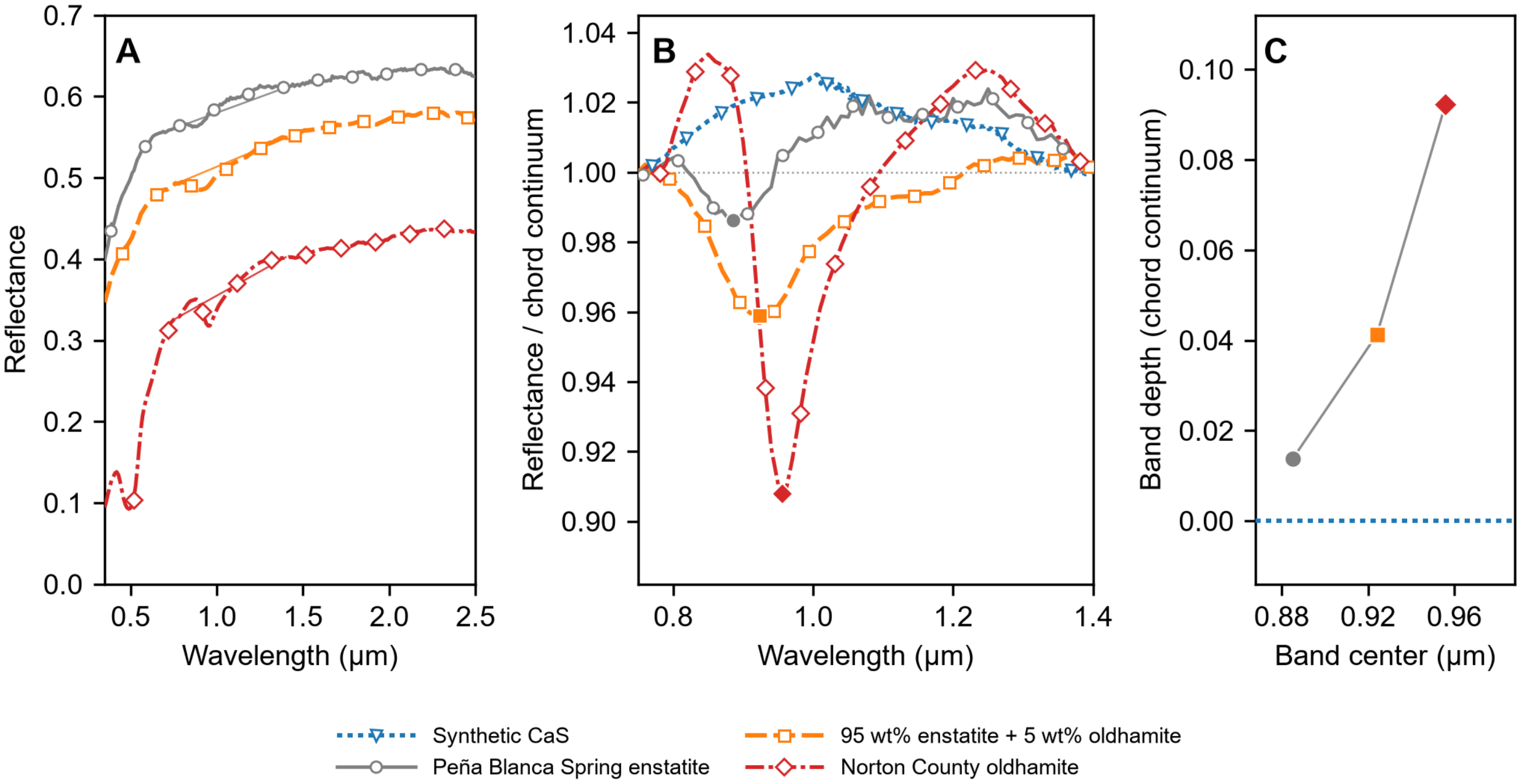

**Figure 4.** The enstatite–oldhamite mixing series of Burbine et al. (2002): an enstatite separate from the Peña Blanca Spring aubrite, a mixture of 95 wt% of that enstatite and 5 wt% oldhamite from the Norton County aubrite, and the Norton County oldhamite, with synthetic CaS (Izawa et al., 2013). (A) Reflectance of the three spectra of the mixing series, with the straight-line (chord) continua, tied at 0.75 and 1.4 µm, against which each band is measured; synthetic CaS, measured in a glovebox at the University of Winnipeg (Methods), is drawn in B and C only. (B) Each spectrum divided by its straight-line continuum; a larger filled symbol marks each band minimum, at the band center and depth plotted in C. (C) Band depth against band center: the enstatite, 0.885 µm and 0.014; the mixture, 0.924 µm and 0.041; the oldhamite, 0.956 µm and 0.092. Synthetic CaS has no band: its depth is zero, drawn in C as a dotted line. The open symbols identify each spectrum independently of color and mark no spectral feature.

# Supplementary Material

## Tianwen-2 target (469219) Kamo‘oalewa is most consistent with an enstatite achondrite

M. R. M. Izawa, J. M. Sunshine, E. A. Cloutis, D. M. Applin

## Supplementary Note 1. The test of the JWST spectrum for the band near 0.93 µm

We tested the JWST spectrum of (469219) Kamo‘oalewa (Methods) for the band near 0.93 µm reported by Sharkey et al. (2026), under rules fixed before the test was run on that spectrum. The JWST spectrum was divided by each of 79 continua: straight lines tied at a short-wavelength anchor within 0.7025–0.8 µm and a long-wavelength anchor within 1.2–1.6 µm, each anchor taken at one point or averaged over ±10 or ±25 nm, and cubic polynomials fitted over a region 60 nm long beginning within 0.7025–0.7725 µm and over 1.1–1.2 µm. Under every continuum except the straight line tied at 0.75 and 1.4 µm, the band depth was taken from a cubic fitted to the continuum-removed spectrum within 0.8–1.1 µm and counted only where the minimum of that cubic lay within 20 nm of 0.93 µm. Under the straight line tied at 0.75 and 1.4 µm, the band depth was taken at the lowest point of the continuum-removed spectrum within 0.8–1.1 µm, wherever in that window it lay. A band counted as detected under a continuum where its depth exceeded the largest of the 95th percentiles of the same depth over copies, with random noise added, of spectra without the band: a quartic fitted to the JWST spectrum outside 0.78–1.15 µm, the straight line through that quartic at 0.75 and 1.4 µm, and a featureless laboratory spectrum. A continuum was retained only where a band 3% deep and 200 nm wide at half maximum, injected at 0.93 µm into the quartic fitted to the JWST spectrum, was detected in at least 80% of 2000 copies with random noise added, with a median center within 20 nm of 0.93 µm and a median depth within 50% of the depth injected. Noise was drawn from the uncertainties quoted with the JWST spectrum and, separately, from those uncertainties multiplied by 0.366, the point-to-point scatter of the JWST spectrum over 1.4–2.4 µm divided by its median quoted uncertainty.

At the quoted uncertainties, the band injected at 0.93 µm was detected in no more than 32% of copies with random noise added under any continuum, and no continuum was retained. At the uncertainties estimated from the point-to-point scatter, four of the 79 continua tested were retained, all of them cubic polynomials with a region beginning within 0.7025–0.7325 µm; under one of them the injected band was detected in a fraction of copies with random noise added that lies within two standard errors of 80%. Under each of the four continua retained at the noise estimated from the scatter, the minimum of the cubic fitted to the continuum-removed spectrum lay at 0.892–0.901 µm, outside the window of 0.91–0.95 µm within which depth was counted. By a rule fixed before the test was run, retention was also judged with bands 150 and 300 nm wide injected at 0.93 µm. With the injected band 150 nm wide, eight continua were retained at the noise estimated from the scatter and none at the quoted uncertainties, and under each of the eight the minimum of the cubic fitted to the continuum-removed spectrum lay outside 0.91–0.95 µm. With the injected band 300 nm wide, no continuum was retained under either estimate of the noise, and under none did the depth recovered from that band injected without noise lie within 50% of the depth injected. A band as deep as the one Sharkey et al. (2026) report near 0.93 µm, which they describe as faint, is near the noise of the JWST spectrum at its quoted uncertainties.

We made the following checks after the result of the band test had been seen. The point-to-point scatter of the JWST spectrum over 0.8–1.1 µm, divided by its median quoted uncertainty, is 0.392, and at that noise one continuum was retained; at 0.408 of the quoted uncertainties and at every larger multiple tried, no continuum was retained with a band 200 nm wide. A band 3% deep and 125–150 nm wide injected at 0.92 µm, the short-wavelength end of the uncertainty Sharkey et al. (2026) give for the center of the band they report, was detected in 31–53% of copies with random noise added at 0.366 of the quoted uncertainties under each of the four continua retained at that noise. Fitted instead with a Gaussian band on a sloping line over 0.8–1.1 µm, the JWST spectrum under each of those four continua has a band centered at 0.911–0.912 µm, 2.8–3.6% deep and 124–132 nm wide at half maximum; for a band of that width, the minimum of the cubic fitted over 0.8–1.1 µm lies 11.0–12.5 nm short of the band center.

Set from the uncertainties estimated from the point-to-point scatter, the threshold for the 2 µm band (Methods) would be 0.5% rather than 1.3%. The closest rock surface bright enough and without the band would then be another spot on the Peña Blanca Spring slab, at rms 0.062 rather than 0.051, under either line for the band, and still no lunar rock surface would meet all three criteria.

The band near 0.49 µm was measured as the 2 µm band is, from the mean reflectance over 0.47–0.52 µm against a line through the means over 0.44–0.46 and 0.54–0.56 µm. In the LBT spectrum of Kamoʻoalewa its depth is 0.8% with an uncertainty of 3.6%, so a band would be detected at 10.8%, three times that uncertainty. A band as deep as that of (64) Angelina, 5.7%, injected into a smooth curve through the LBT spectrum, reaches that threshold in 8.0–8.5% of noisy copies of the spectrum, and in 13.0–14.1% when the noise and the threshold are both set from the uncertainties estimated from the point-to-point scatter.

## Supplementary Note 2. The laser-irradiation series

In three ordinary chondrites of the RELAB suite, measured as pressed pellets before and after successive pulsed-laser doses (5 mJ, then a further 10 mJ, and for the Château-Renard (L6) pellet a further 20 mJ, as RELAB records them), the band depth near 1 µm against the convex hull (Methods) is smaller after the last dose than before irradiation, and smaller after each dose than before it except for the first dose given to the Athens (LL6) pellet, after which it is 21.4% against 21.3% before. Each irradiation series is of one pellet, measured repeatedly, so grain size and packing are held fixed within it, except at the last Athens measurement, which RELAB records as a damaged surface. Across the irradiation series, the band depth of a pellet before irradiation is at most 1.31 times its depth after the last dose.

Between the measurement before irradiation and that after the last laser dose, the reflectance at 0.56 µm of the irradiated pellets falls from 0.32 to 0.20 for Cynthiana (L/LL4), from 0.40 to 0.19 for Château-Renard (L6) and from 0.39 to 0.27 for Athens (LL6). The reflectance at 0.56 µm of the Athens (LL6) pellet at its last measurement is higher than after the first dose, 0.27 compared with 0.25, at the measurement at which RELAB records the pellet's surface as damaged. After the last laser dose, all three irradiated pellets have a reflectance at 0.56 µm below 0.318, the lower limit (Methods), and all three were at or above that limit before irradiation.

RELAB also holds pulsed-laser series of seven chips, given two to four doses of 20 mJ each, as RELAB records them, and spectra of two powders of Elenovka (L5) before and after laser irradiation. From the measurement before irradiation to that after the last dose, the band depth near 1 µm against the convex hull goes from 35.7% to 24.3% for Ehole (H5), from 34.9% to 23.1% for Château-Renard (L6), from 20.5% to 13.2% for Hedjaz (L3.7–6), from 37.1% to 23.0% for Appley Bridge (LL6), from 15.7% to 8.6% for Burnwell (H4-an), from 13.0% to 16.7% for Hamlet (LL4), and from 32.9% to 14.5% and from 36.1% to 35.0% for the two powders of Elenovka. The band of the Paragould (LL5) chip falls from 8.5% to 2.7% after two doses; after the third, the lowest point against the hull lies at the edge of the 0.8–1.1 µm window, and no band can be measured. Every spectrum of the seven chips and of the two powders reflects less than 0.318 at 0.56 µm. Three spectra of laser-irradiated Tsarev (L5), for which RELAB holds no measurement from before irradiation, reflect 0.06–0.15 at 0.56 µm.

## Supplementary Note 3. Lunar powders and maskelynite, and spectra left out

The bright lunar powders closest to Kamoʻoalewa in shape are of three Apollo 16 impact melts: 67627, at rms 0.049 and with a reflectance of 0.32 at 0.56 µm; 69935, at rms 0.050 and 0.35; and 67936, at rms 0.058 and 0.37. Of the three, only the powder of 67627 meets all three criteria; the powders of 69935 and 67936 have a 2 µm band. The <10 µm fraction of soil 61221 follows, at rms 0.059 and with a reflectance of 0.32. Maskelynite separated from the heavily shocked Mg-suite norite 78235 (Meyer, 2010), a lunar highland rock, lies at rms 0.23, and maskelynite from the lunar basaltic meteorite MIL 05035 lies at rms 0.18.

RELAB holds a third spectrum of the <10 µm fraction of soil 61221 (cls65j), which it records as a second pass for verification, at rms 0.031 and with a reflectance of 0.34. The two spectra compared differ from each other in shape by rms 0.009, and cls65j differs from both by 0.042, so it was not compared. The spectrum cls65j would meet all three criteria.

We measured 38 RELAB spectra of terrestrial plagioclase and maskelynite and did not compare them, because terrestrial plagioclase is a poor analog for that of the lunar highlands. The normative plagioclase of the feldspathic lunar meteorites, which sample the lunar highlands, averages $An_{95–97}$ (Korotev et al., 2003), whereas plagioclase in anorthosite from near the Manicouagan impact structure is $An_{50–52}$ (Reitze et al., 2021); RELAB records an analyzed composition with none of the 38. The samples are plagioclase from the Manicouagan and Mistastin impact structures (Grieve, 2006), plagioclase from a gabbroic norite and one plagioclase of unrecorded origin, some of them unshocked. Of the 38, 27 would meet all three criteria. The closest to Kamoʻoalewa in shape, from one Manicouagan sample shocked to 15–20 GPa and recorded as 30% altered, lies at rms 0.036 and 0.041 in two splits over 0.5–2.5 µm (its spectra begin at 0.5 µm), and reflects 0.49 and 0.42 at 0.56 µm; the others lie at rms 0.056 or more.

## Supplementary Note 4. Meteorites of other classes

We tested 1746 RELAB spectra of meteorites other than aubrites, enstatite chondrites, ordinary chondrites and lunar meteorites against the three criteria (Methods), with the same measurements of brightness and of the two bands: every RELAB spectrum of such a meteorite over at least 0.4–2.5 µm, except those of thin sections. We took the class of each meteorite from the Meteoritical Bulletin Database (2026) for the name RELAB gives, and, for the 126 spectra whose name leads to no entry in the database, from RELAB's description. In RELAB's index the spectrum c1mb34 is listed as one of the lodranite MAC 88177, but the note recorded with the measurement describes the Mundrabilla iron polished with sandpaper, and its data are those of the Mundrabilla spectrum c0mb34. Of the 1746, three repeat a measurement already counted, and four were not counted, because their reflectance exceeds 1.2: two of the Mundrabilla iron, one of the Yamato 8451 pallasite and one of a troilite nodule from an iron meteorite. One powder listed in RELAB as "MM-01 (ALH84001)" was left out: it has neither pyroxene band, whereas the eight other RELAB spectra of Allan Hills 84001 have a 2 µm band 15–44% deep and a band near 1 µm 31–66% deep, so it cannot be taken as the meteorite.

None of the 240 spectra of eucrites, 150 of howardites, 97 of diogenites, twenty of mesosiderites, 23 of brachinites, 48 of acapulcoites and 34 of lodranites meets all three criteria, although 105, 66, 47, four, three, two and one of them are bright enough. With a limit of 6% for the band near 1 µm, one of them would: a chip of the magnesian eucrite Allan Hills 85001, with a band 5.3% deep. The brightest spectrum of the ungrouped achondrite Graves Nunataks 06129, of its white material, reflects 0.34 at 0.56 µm and has no 2 µm band, but its band near 1 µm is 11.5% deep. Of the 102 Martian spectra, 22 are bright enough, and none meets all three criteria. Of the 725 spectra of carbonaceous chondrites, four are bright enough, and two meet all three criteria: a powder of a calcium–aluminum-rich inclusion from Allende, at rms 0.040, and a chip listed as a CV3 chondrite with a carbonate coating, at rms 0.174. The other spectra that meet all three are of metal on polished slabs: five of the Mundrabilla and Landes irons and three of the Imilac and Esquel pallasites, at rms 0.083–0.127. No ureilite, R chondrite, winonaite, angrite or K chondrite spectrum is bright enough, and no other spectrum meets all three criteria.

## Supplementary References

# Tables

**Supplementary Table 1.** The spectra compared with the spectrum of (469219) Kamo‘oalewa (Methods), grouped by source, with each measurement counted once. For each source the table gives the laboratory and instrument, the viewing geometry (i, angle of incidence; e, angle of emission), the wavelength range recorded for its spectra, and whether they have been published: “previously published” marks spectra whose publication or public database the laboratory column names, and “new here” marks spectra reported here for the first time. Each spectrum was compared over the part of 0.38–2.5 µm it covers (Methods). The RELAB mixtures are enstatite with 5 wt% oldhamite (Burbine et al., 2002) and, from the same study, opaque-free Norton County aubrite with 10 wt% synthetic troilite. Abbreviations: RELAB, Reflectance Experiment Laboratory, Brown University; C-TAPE, Centre for Terrestrial and Planetary Exploration, University of Winnipeg; ASD, Analytical Spectral Devices.

| Source / suite | Spectra | Laboratory, instrument | Geometry | λ range (μm) | Status |
| --- | ---: | --- | --- | --- | --- |
| C-TAPE enstatite chondrites | 13 | C-TAPE, University of Winnipeg; ASD FieldSpec Pro | i = 30°, e = 0° | 0.35–2.5 | new here |
| C-TAPE terrestrial enstatite separate (PYX070) | 2 | C-TAPE, University of Winnipeg; ASD FieldSpec Pro | i = 30°, e = 0° | 0.35–2.5 | new here |
| Royal Ontario Museum slabs | 24 | C-TAPE, University of Winnipeg; ASD FieldSpec Pro | i = 30°, e = 0° | 0.35–2.5 | new here |
| C-TAPE Northwest Africa 974 | 2 | C-TAPE, University of Winnipeg; ASD FieldSpec Pro | i = 30°, e = 0° | 0.35–2.5 | new here |
| Norton County slab points (University of New Mexico loan) | 21 | C-TAPE, University of Winnipeg; ASD FieldSpec Pro | i = 30°, e = 0° | 0.35–2.5 | new here |
| C-TAPE meteorites and mineral separates | 14 | C-TAPE, University of Winnipeg; ASD FieldSpec Pro | i = 30°, e = 0° | 0.35–2.5 | new here |
| Gaffey collection samples | 21 | C-TAPE, University of Winnipeg; ASD FieldSpec Pro | i = 30°, e = 0° | 0.35–2.5 | new here |
| RELAB aubrites, mineral separates and opaque-depleted fractions of aubrites, and opaque-free separates of Happy Canyon | 49 | RELAB (Pieters and Hiroi, 2004); bidirectional spectrometer, with a Nicolet FTIR mid-infrared splice on one spectrum | bidirectional | 0.28–25.921 | previously published |

| **Source / suite** | **Spectra** | **Laboratory, instrument** | **Geometry** | **λ range (µm)** | **Status** |
| --- | ---: | --- | --- | --- | --- |
| RELAB mixtures | 2 | RELAB (Pieters and Hiroi, 2004); bidirectional spectrometer | bidirectional | 0.3–2.6 | previously published |
| RELAB enstatite chondrite survey | 12 | RELAB (Pieters and Hiroi, 2004); bidirectional spectrometer, each spectrum with a Nicolet FTIR mid-infrared splice | bidirectional | 0.28–25.05 | previously published |
| RELAB enstatite chondrites | 57 | RELAB (Pieters and Hiroi, 2004); bidirectional spectrometer | bidirectional | 0.28–2.6 | previously published |
| RELAB Abee heated series | 11 | RELAB (Pieters and Hiroi, 2004); bidirectional spectrometer | bidirectional | 0.3–2.6 | previously published |
| RELAB spectrum of the C-TAPE enstatite separate from Happy Canyon | 1 | RELAB (Pieters and Hiroi, 2004); bidirectional spectrometer | bidirectional | 0.3–3.6 | previously published |
| Literature (Wagner et al., 1987) | 3 | From Wagner et al. (1987) | i = 30°, e = 30°; far ultraviolet, i = e = 7.5°; scaled to normal albedo at 0.554 µm | 0.092–1.8 | previously published |
| E-type asteroid (64) Angelina | 1 | Small Main-Belt Asteroid Spectroscopic Survey (SMASS-II; Bus and Binzel, 2002) | telescopic | 0.435–0.925 | previously published |
| Bus–DeMeo Xe-class mean | 1 | Mean spectrum of the Bus–DeMeo taxonomy (DeMeo et al., 2009) | telescopic | 0.45–2.45 | previously published |

| **Source / suite** | **Spectra** | **Laboratory, instrument** | **Geometry** | **λ range (µm)** | **Status** |
| --- | ---: | --- | --- | --- | --- |
| Apollo soils (C-TAPE) | 12 | C-TAPE, University of Winnipeg (Izawa et al., 2014); stitched Maya2000 PRO, ASD FieldSpec Pro and D&P Model 102F | i = 30°, e = 0° over 0.35–2.5 µm | 0.26–5.399 | previously published |
| Apollo 14 soil 14163 (Lunar Soil Characterization Consortium) | 1 | RELAB, for the Lunar Soil Characterization Consortium (Pieters et al., 2000; Taylor et al., 2001, 2010) | bidirectional | 0.3–2.6 | previously published |
| Cherokee Springs (C-TAPE) | 3 | C-TAPE, University of Winnipeg; ASD FieldSpec Pro | i = 30°, e = 0° | 0.35–2.5 | new here |
| RELAB ordinary chondrites | 616 | RELAB, via the NASA Planetary Data System (PDS) Geosciences Node Spectral Library | bidirectional | 0.28–3.6 | previously published |
| RELAB lunar samples and meteorites | 781 | RELAB, via the NASA Planetary Data System (PDS) Geosciences Node Spectral Library | bidirectional | 0.28–3.5 | previously published |
| C-TAPE lunar rocks and meteorites | 247 | C-TAPE, University of Winnipeg; ASD FieldSpec Pro | i = 30°, e = 0° | 0.35–2.5 | new here |